\documentclass[10pt,journal]{IEEEtran}
\usepackage[T1]{fontenc}
\usepackage{amsmath,amssymb,bm}
\usepackage{cite}
\usepackage{graphicx}
\usepackage[caption=false,font=footnotesize]{subfig}
\usepackage{booktabs}
\usepackage{algorithm}
\usepackage{algpseudocode}
\usepackage{microtype}
\usepackage{multirow}
\usepackage[colorlinks=true,linkcolor=blue,citecolor=blue,urlcolor=blue]{hyperref}

\graphicspath{{figures/}}
\newcommand{\dd}{\mathop{}\!\mathrm{d}}
\newcommand{\jj}{\mathrm{j}}
\newcommand{\T}{\mathrm{T}}
\newcommand{\R}{\mathrm{R}}
\newcommand{\C}{\mathrm{C}}
\newcommand{\Sg}{\mathrm{S}}
\newcommand{\norm}[1]{\lVert#1\rVert}
\newcommand{\modelref}[1]{\eqref{#1}}

\newtheorem{proposition}{Proposition}

\hypersetup{pdftitle={Flexible Continuous-Aperture Array for ISAC},
  pdfauthor={Yuanshuo Gang and Tianqi Mao}}
\title{Flexible Continuous-Aperture Array for ISAC}
\author{
Yuanshuo~Gang,~\IEEEmembership{Graduate Student Member,~IEEE},  
Tianqi~Mao,~\IEEEmembership{Member,~IEEE}

\vspace{-1cm}

\thanks{
Y. Gang and T. Mao are with State Key Laboratory of Environment Characteristics and Effects for Near-space, Beijing Institute of Technology, Beijing, China (e-mail: \{gangys, maotq\}@bit.edu.cn). 
\emph{(Corresponding author: Tianqi Mao).}}

}

\begin{document}
\bstctlcite{letter-bib-style}
\maketitle

\begin{abstract}
A flexible continuous-aperture array (FCAPA) is introduced for downlink integrated sensing and communication (ISAC). The source current distributions and aperture shapes are jointly optimized to balance the communication and sensing signal-to-noise ratios (SNRs). For given aperture shapes, closed-form expressions are derived for the optimal transmit and receive source current distributions and the SNR Pareto boundary. These expressions reveal that the receive aperture shape affects only the sensing SNR through a multiplicative gain independent of the transmit design. Accordingly, projected gradient ascent is employed to optimize the receive aperture shape once and subsequently optimize the transmit aperture shape for each desired SNR tradeoff. Simulations show that FCAPA achieves a more favorable tradeoff between communication and sensing SNRs than CAPA, conventional multiple-input multiple-output (MIMO), or flexible MIMO.
\end{abstract}


\section{Introduction}
\label{sec:introduction}
Integrated sensing and communication (ISAC) is envisioned as a key capability of sixth-generation (6G) networks, unifying wireless data transmission and radar sensing through shared spectrum and hardware to support autonomous driving and the low-altitude economy~\cite{liu2022isac}. In such systems, multiple-input multiple-output (MIMO) arrays can further enhance communication and sensing (C\&S) performance by providing spatial degrees of freedom for directional beamforming and interference suppression~\cite{mao2026ma_isac}. As operating frequencies increase, compensating for propagation loss calls for higher array gains, but dense conventional arrays incur substantial hardware and beamforming costs~\cite{wang2024xlmimo,yang2025flexible}. Moreover, conventional arrays can adjust the excitation only at discrete element locations, limiting their control over the aperture current distribution~\cite{capa_survey}. These limitations motivate array architectures that provide finer aperture control with lower hardware complexity.

Continuous-aperture array (CAPA) technology exploits the entire aperture through a continuous source current distribution, enabling fine control of electromagnetic fields with a limited number of radio frequency chains~\cite{capa_survey}. Compared with spatially discrete arrays, CAPA achieved larger C\&S Pareto regions~\cite{capa_isac}, improved rate-Cram\'er-Rao bound tradeoffs~\cite{rate_crb}, and larger achievable C\&S rate regions in both the downlink and uplink~\cite{uplink_capa}. In these designs, the fixed aperture geometry limits beamforming to current control. On the other hand, a flexible intelligent metasurface (FIM) can vary the propagation distances from its elements to the user and target~\cite{fim_isac}. The resulting phase shifts change how the fields combine at both locations. Inspired by FIM philosophy, the \textit{flexible CAPA (FCAPA)} architecture was recently introduced for downlink multiuser weighted sum rate maximization~\cite{fcapa_final}. In ISAC, FCAPA can reshape the aperture to adjust the C\&S channel gains and correlation, then adapt the continuous current to the resulting channels. However, to the best of our knowledge, FCAPA has not yet been explored for ISAC.

To fill this gap, this paper presents \textit{the first study of FCAPA-enabled ISAC}. We consider a downlink system in which a base station (BS) uses separate transmit and receive FCAPAs to simultaneously serve a user and sense a target. We formulate a weighted max-min problem to jointly optimize the source currents and aperture shapes under power and deformation constraints. For given shapes, we derive the optimal transmit and receive currents and the Pareto boundary of the C\&S signal-to-noise ratios (SNRs) in closed form. These expressions reveal that reshaping the transmit aperture can alter both the scale and shape of the boundary by changing the channel gains and correlation. Under optimal receive combining, reshaping the receive aperture scales only the sensing SNR by a factor common to all boundary points. With separate deformation constraints, we can therefore use projected gradient ascent to optimize the receive shape once and the transmit shape for each desired tradeoff. Simulations show that FCAPA outperforms CAPA, flexible MIMO, and conventional MIMO in both SNRs across a range of aperture sizes and deformation limits.

\section{System Model}
\label{sec:system}
\begin{figure}[!t]
\centering
\includegraphics[width=0.85\columnwidth]{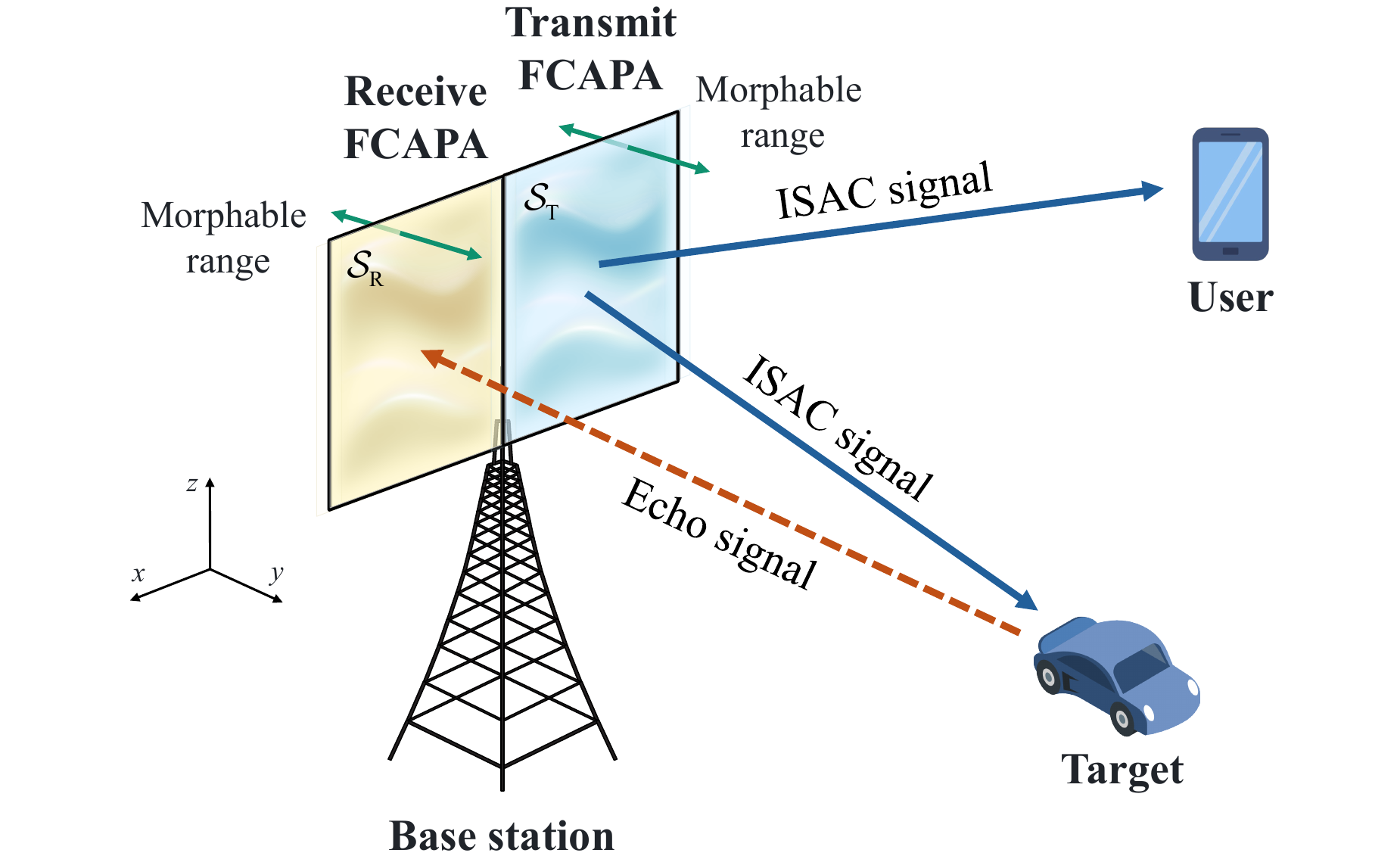}
\caption{Illustration of the FCAPA-enabled ISAC system.}
\label{fig:system-model}
\end{figure}

\setlength{\abovedisplayskip}{4pt plus 2pt minus 1pt}
\setlength{\belowdisplayskip}{\abovedisplayskip}
\setlength{\belowdisplayshortskip}{\abovedisplayskip}
As shown in Fig.~\ref{fig:system-model}, the BS employs separate transmit and receive FCAPAs for downlink ISAC. The transmit FCAPA serves a single-antenna user and illuminates a point target, while the receive FCAPA collects the target echo.

\subsection{FCAPA Architecture}
The transmit and receive apertures have spatially separated rectangular reference regions $\mathcal U_i\subset\mathbb R^2$ in the $x$--$z$ plane, where $i\in\{\T,\R\}$. To account for deformation along the $y$-axis, we parameterize each aperture surface $\mathcal S_i$ as~\cite{fcapa_final}
\begin{equation}
\mathbf s_i(u,v)=[u,g_i(u,v),v]^{\mathsf T},\quad (u,v)\in\mathcal U_i,
\label{eq:surface}
\end{equation}
where $g_i(u,v)$ represents the surface deformation field, with $g_i(u,v)\equiv 0$ recovering CAPA. Under this mapping, the reference area element $\dd u\dd v$ corresponds to the surface element $\dd S_i=\zeta_i(u,v)\dd u\dd v$ on $\mathcal S_i$, where $\zeta_i(u,v)=\sqrt{1+(\partial_u g_i(u,v))^2+(\partial_v g_i(u,v))^2}$ is the surface Jacobian factor and $\partial_u$ and $\partial_v$ denote partial derivatives.

The BS performs transmit beamforming by controlling the amplitude and phase of the source current over $\mathcal S_\T$. For narrowband single-carrier transmission with fixed $z$ polarization, the vector source current can be expressed as
\begin{equation}
\mathbf J(\mathbf s_\T(u,v))=\hat{\mathbf u}_zJ_\T(\mathbf s_\T(u,v))x,
\label{eq:current}
\end{equation}
where $\hat{\mathbf u}_z=[0,0,1]^{\mathsf T}$ specifies the polarization, $J_\T(\mathbf s_\T(u,v))$ denotes the complex source current distribution in $\mathrm{A/m}$, and $x\in\mathbb C$ is the information symbol with $\mathbb E|x|^2=1$. On the receive surface $\mathcal S_\R$, we use an equivalent source current distribution $J_\R(\mathbf s_\R(u,v))$, also in $\mathrm{A/m}$, to combine the $z$ component of the incident field.

\subsection{EM Channel Model}
\subsubsection{Communication Channel}
The source current distributed over the transmit FCAPA radiates an electromagnetic (EM) field through free space. According to Maxwell's equations, the total electric field is given by
\begin{equation}
\mathbf e(\mathbf r)=\int_{\mathcal S_\T}\mathbf G(\mathbf r,\mathbf s_\T(u,v))\mathbf J(\mathbf s_\T(u,v))\dd S_\T\in\mathbb C^3,
\label{eq:field}
\end{equation}
where $\mathbf r\in\mathbb R^3$ denotes the observation point and $\mathbf G\in\mathbb C^{3\times3}$ is the dyadic Green's function. In the radiating region, the free space Green's function is written as~\cite{capa_isac}
\begin{equation}
\mathbf G(\mathbf r,\mathbf s)=
\frac{-\jj\eta e^{-\jj\kappa\norm{\mathbf r-\mathbf s}}}{2\lambda\norm{\mathbf r-\mathbf s}}
\left(\mathbf I_3-\frac{(\mathbf r-\mathbf s)(\mathbf r-\mathbf s)^{\mathsf T}}{\norm{\mathbf r-\mathbf s}^2}\right),
\label{eq:green}
\end{equation}
where $\mathbf s\in\mathbb R^3$ denotes a generic source point, $\kappa=2\pi/\lambda$ is the wavenumber, and $\lambda$ and $\eta$ represent the wavelength and intrinsic impedance, respectively. Substituting~\eqref{eq:current} into~\eqref{eq:field} and projecting the resulting field onto the user's receive polarization yields the scalar communication channel response $H_\C(\mathbf s_\T(u,v))=\hat{\mathbf u}_\C^{\mathsf T}\mathbf G(\mathbf r_\C,\mathbf s_\T(u,v))\hat{\mathbf u}_z$, where $\mathbf r_\C,\hat{\mathbf u}_\C\in\mathbb R^3$ denote the user's position and unit receive polarization vector, respectively.

\subsubsection{Sensing Channel}
We model the target as an equivalent point source with a single scattering polarization. The resulting echo field at the receive FCAPA is given by
\begin{equation}
\mathbf e_\Sg(\mathbf s_\R(u,v))=\alpha_\Sg\mathbf G(\mathbf s_\R(u,v),\mathbf r_\Sg)
\hat{\mathbf u}_\Sg\hat{\mathbf u}_\Sg^{\mathsf T}\mathbf e(\mathbf r_\Sg),
\label{eq:echo-field}
\end{equation}
where $\mathbf r_\Sg\in\mathbb R^3$ denotes the target position and $\hat{\mathbf u}_\Sg\in\mathbb R^3$ is its known unit scattering polarization vector. In addition, the effective scattering coefficient $\alpha_\Sg$ accounts for both target scattering and the conversion of the incident electric field into the current moment of the equivalent point source. Using~\eqref{eq:current} and~\eqref{eq:field} in~\eqref{eq:echo-field} separates the transmit and receive propagation stages. Projecting the incident and echo fields onto the target and receiver polarizations, respectively, yields the two scalar sensing channel responses. By reciprocity of the dyadic Green's function~\cite{capa_isac}, both responses is expressed as
\begin{equation}
H_{\Sg,i}(\mathbf s_i(u,v))=\hat{\mathbf u}_\Sg^{\mathsf T}\mathbf G(\mathbf r_\Sg,\mathbf s_i(u,v))\hat{\mathbf u}_z.
\label{eq:sensing-channel}
\end{equation}
Therefore, the round-trip sensing channel response from $\mathbf s_\T(u,v)$ to $\mathbf s_\R(u',v')$ is $\alpha_\Sg H_{\Sg,\R}(\mathbf s_\R(u',v'))H_{\Sg,\T}(\mathbf s_\T(u,v))$.

\subsection{Received Signal Model}
\setlength{\abovedisplayskip}{3pt plus 2pt minus 2.5pt}
\setlength{\belowdisplayskip}{\abovedisplayskip}
\setlength{\belowdisplayshortskip}{\abovedisplayskip}
The BS uses the same waveform to convey the information symbol $x$ to the user and illuminate the target. After propagation through the channel, the received signal at the user is given by
\begin{equation}
y_\C=\left(\int_{\mathcal S_\T}H_\C(\mathbf s_\T(u,v))J_\T(\mathbf s_\T(u,v))\dd S_\T\right)x+n_\C,
\label{eq:yc}
\end{equation}
where $n_\C\sim\mathcal{CN}(0,\sigma_\C^2)$ denotes the additive noise at the user.

After delay alignment and self-interference cancellation, the BS uses the receive source current distribution $J_\R(\mathbf s_\R(u,v))$ to combine the echo across $\mathcal S_\R$. With the channel responses in~\eqref{eq:sensing-channel}, the combined echo can be expressed as
\begin{equation}
\begin{aligned}
y_\Sg={}&\alpha_\Sg x\int_{\mathcal S_\T}H_{\Sg,\T}(\mathbf s_\T(u,v))J_\T(\mathbf s_\T(u,v))\dd S_\T\\
&\ \times\int_{\mathcal S_\R}J_\R^*(\mathbf s_\R(u,v))H_{\Sg,\R}(\mathbf s_\R(u,v))\dd S_\R+\widetilde n_\Sg,
\end{aligned}
\label{eq:ys}
\end{equation}
where $\widetilde n_\Sg=\int_{\mathcal S_\R}J_\R^*(\mathbf s_\R(u,v))n_\Sg(\mathbf s_\R(u,v))\dd S_\R$ represents the noise after combining. The noise $n_\Sg(\mathbf s_\R(u,v))$ on $\mathcal S_\R$ is modeled as a zero-mean circularly symmetric complex Gaussian field with covariance $\mathbb E[n_\Sg(\mathbf s_\R(u,v))n_\Sg^*(\mathbf s_\R(u',v'))]=\sigma_\Sg^2\delta_{\mathcal S_\R}(\mathbf s_\R(u,v),\mathbf s_\R(u',v'))$, where $\delta_{\mathcal S_\R}$ denotes the Dirac delta with respect to $\dd S_\R$ and $\sigma_\Sg^2$ is the spatial noise intensity. Since the noise is spatially white, the noise power after combining is $\mathbb E|\widetilde n_\Sg|^2=\sigma_\Sg^2\int_{\mathcal S_\R}|J_\R(\mathbf s_\R(u,v))|^2\dd S_\R$.

We assume that $x$, $\alpha_\Sg$, $n_\C$, and the noise field $n_\Sg(\cdot)$ are mutually independent. Note that the average echo power in~\eqref{eq:ys} depends on the distribution of $\alpha_\Sg$ only through its second moment $\beta_\Sg=\mathbb E|\alpha_\Sg|^2>0$, which is assumed to be known~\cite{capa_isac}. From~\eqref{eq:yc} and~\eqref{eq:ys}, the communication SNR and the average sensing SNR are given by
\begin{subequations}
\label{eq:snr}
\begin{align}
\gamma_\C&=\frac{\left|\int_{\mathcal S_\T}H_\C(\mathbf s_\T(u,v))J_\T(\mathbf s_\T(u,v))\dd S_\T\right|^2}{\sigma_\C^2},\label{eq:snrc}\\
\gamma_\Sg&=\frac{\beta_\Sg\left|\int_{\mathcal S_\T}H_{\Sg,\T}(\mathbf s_\T(u,v))J_\T(\mathbf s_\T(u,v))\dd S_\T\right|^2}{\sigma_\Sg^2\int_{\mathcal S_\R}|J_\R(\mathbf s_\R(u,v))|^2\dd S_\R}\nonumber\\[-1pt]
&\quad\times\left|\int_{\mathcal S_\R}J_\R^*(\mathbf s_\R(u,v))H_{\Sg,\R}(\mathbf s_\R(u,v))\dd S_\R\right|^2.
\label{eq:snrs}
\end{align}
\end{subequations}

\subsection{Problem Formulation}
To balance the two SNRs for given user and target positions, we formulate the following weighted max-min problem over the source current distributions and aperture shapes:
\begin{subequations}
\label{eq:problem}
\begin{align}
&\underset{\substack{\{J_i(\mathbf s_i(u,v)),g_i(u,v)\}_{i\in\{\T,\R\}},\tau\geq0}}{\max}\quad\tau\label{eq:objective}\\
&\text{s.t.}\quad\gamma_\C\geq\mu\tau,\quad\gamma_\Sg\geq(1-\mu)\tau,\label{eq:snr-constraints}\\
&\phantom{\text{s.t.}\quad}\int_{\mathcal S_\T}|J_\T(\mathbf s_\T(u,v))|^2\dd S_\T\leq P_\T,\label{eq:power}\\
&\phantom{\text{s.t.}\quad}\int_{\mathcal S_\R}|J_\R(\mathbf s_\R(u,v))|^2\dd S_\R=P_{\R,0},\label{eq:rxnorm}\\
&\phantom{\text{s.t.}\quad}|g_i(u,v)-g_{i,0}(u,v)|\leq\xi_i/2,\label{eq:box}
\end{align}
\end{subequations}
where $\mu\in[0,1]$ sets the relative SNR requirements in~\eqref{eq:snr-constraints} and $\tau$ is their common scaling factor. Constraint~\eqref{eq:power} limits the transmit power to $P_\T$. Scaling $J_\R$ by any nonzero constant leaves $\gamma_\Sg$ unchanged. Thus,~\eqref{eq:rxnorm} fixes the squared $L^2$-norm of $J_\R$ at $P_{\R,0}>0$ without loss of optimality. Both $P_\T$ and $P_{\R,0}$ are measured in $\mathrm A^2$. For $i\in\{\T,\R\}$ and all $(u,v)\in\mathcal U_i$, the deformation constraint~\eqref{eq:box} restricts $g_i(u,v)$ to an interval of width $\xi_i\geq0$ centered at $g_{i,0}(u,v)$. Aperture deformation changes both the channel responses and the surface area elements. As a result, the aperture shapes and source currents are nonlinearly coupled, making~\eqref{eq:problem} nonconvex.

\section{Proposed Algorithm Design}
\label{sec:current-design}
In this section, we first derive the optimal currents and the SNR Pareto boundary for fixed aperture shapes and then optimize the shapes by projected gradient ascent.

\subsection{Source Current Distribution Optimization}
It is worth noting that the receive current affects only $\gamma_\Sg$ and that its norm constraint~\modelref{eq:rxnorm} is independent of the transmit current. Therefore, we optimize the receive current first.
\subsubsection{Receive Source Current}
The Cauchy-Schwarz bound on the receive integral in~\modelref{eq:snrs} is attained when $J_\R(\mathbf s_\R(u,v))\propto H_{\Sg,\R}(\mathbf s_\R(u,v))$. Under~\modelref{eq:rxnorm}, an optimal receive current is thus given by
\begin{equation}
J_\R^\star(\mathbf s_\R(u,v))=
\sqrt{\frac{P_{\R,0}}{A_{\Sg,\R}}}\,H_{\Sg,\R}(\mathbf s_\R(u,v)),
\label{eq:optimal-receive-current}
\end{equation}
where $A_{\Sg,\R}=\int_{\mathcal U_\R}|H_{\Sg,\R}(\mathbf s_\R(u,v))|^2\zeta_\R(u,v)\dd u\dd v$ denotes the receive sensing channel gain. To isolate the effect of the receive shape, we substitute~\eqref{eq:optimal-receive-current} into~\modelref{eq:snrs}, yielding
\begin{equation}
\gamma_\Sg=\frac{\beta_\Sg A_{\Sg,\R}}{\sigma_\Sg^2}
\Bigl|\int_{\mathcal S_\T}\!H_{\Sg,\T}(\mathbf s_\T(u,v))J_\T(\mathbf s_\T(u,v))\dd S_\T\Bigr|^2.
\label{eq:receive-reduced-snr}
\end{equation}
For any fixed transmit design, $\gamma_\Sg$ is proportional to $A_{\Sg,\R}$, whereas $\gamma_\C$ in~\modelref{eq:snrc} is independent of the receive shape. Increasing $A_{\Sg,\R}$ thus never reduces the feasible range of $\tau$. Since~\modelref{eq:box} constrains the shapes separately, we can maximize $A_{\Sg,\R}$ once for all $\mu$.

\subsubsection{Transmit Source Current}
By~\modelref{eq:snrc} and~\eqref{eq:receive-reduced-snr}, any nonzero component of $J_\T(\mathbf s_\T(u,v))$ orthogonal to both $H_\C^*(\mathbf s_\T(u,v))$ and $H_{\Sg,\T}^*(\mathbf s_\T(u,v))$ consumes power without improving either SNR. Hence, we can restrict the transmit current to their span. To characterize the SNR tradeoff, we define the normalized channel correlation as
\begin{equation}
\rho e^{\jj\varphi}=
\frac{\int_{\mathcal S_\T}H_\C(\mathbf s_\T(u,v))H_{\Sg,\T}^*(\mathbf s_\T(u,v))\dd S_\T}
{\sqrt{A_\C A_{\Sg,\T}}},
\label{eq:channel-correlation}
\end{equation}
where $A_\C=\int_{\mathcal S_\T}|H_\C(\mathbf s_\T(u,v))|^2\dd S_\T$ denotes the communication channel gain and $A_{\Sg,\T}=\int_{\mathcal S_\T}|H_{\Sg,\T}(\mathbf s_\T(u,v))|^2\dd S_\T$ is the transmit sensing channel gain. Here, $\rho\in[0,1]$ and $\varphi$ denote the correlation magnitude and phase, respectively. We set $\varphi=0$ when $\rho=0$. The individual maximum SNRs are $\gamma_\C^{\max}=P_\T A_\C/\sigma_\C^2$ and $\gamma_\Sg^{\max}=P_\T\beta_\Sg A_{\Sg,\R}A_{\Sg,\T}/\sigma_\Sg^2$.

\begin{proposition}
For fixed aperture shapes and $0\leq\rho<1$, an optimal transmit source current distribution for each point on the Pareto boundary is given by
\begin{equation}
\begin{aligned}
&J_\T^\star(\mathbf s_\T(u,v);\widehat\gamma_\C)\\
&=\sqrt{P_\T}\Biggl[
\left(\sqrt{\widehat\gamma_\C}-\rho\sqrt{\frac{1-\widehat\gamma_\C}{1-\rho^2}}\right)
\frac{H_\C^*(\mathbf s_\T(u,v))}{\sqrt{A_\C}}\\
&\qquad+e^{-\jj\varphi}\sqrt{\frac{1-\widehat\gamma_\C}{1-\rho^2}}
\frac{H_{\Sg,\T}^*(\mathbf s_\T(u,v))}{\sqrt{A_{\Sg,\T}}}\Biggr],
\end{aligned}
\label{eq:optimal-transmit-family}
\end{equation}
where $\widehat\gamma_\C=\gamma_\C/\gamma_\C^{\max}\in[\rho^2,1]$ is the normalized communication SNR. These currents use power $P_\T$ and achieve
\begin{subequations}
\label{eq:current-pareto-boundary}
\begin{align}
\gamma_\C&=\gamma_\C^{\max}\widehat\gamma_\C,\label{eq:current-pareto-communication}\\
\gamma_\Sg&=\gamma_\Sg^{\max}
\left[\rho\sqrt{\widehat\gamma_\C}+\sqrt{(1-\rho^2)(1-\widehat\gamma_\C)}\right]^2.
\label{eq:current-pareto-sensing}
\end{align}
\end{subequations}
\end{proposition}
\begin{IEEEproof}
For fixed $\widehat\gamma_\C$, the transmit current component along $H_\C^*(\mathbf s_\T(u,v))$ uses power $P_\T\widehat\gamma_\C$. The normalized conjugated sensing channel has components parallel and orthogonal to this direction with norms $\rho$ and $\sqrt{1-\rho^2}$. By Cauchy-Schwarz, allocating the remaining power along the orthogonal component for in-phase addition at the target maximizes~\eqref{eq:receive-reduced-snr}, yielding~\eqref{eq:optimal-transmit-family} and~\eqref{eq:current-pareto-boundary}. On $[\rho^2,1]$, $\gamma_\C$ increases and $\gamma_\Sg$ decreases. The sensing optimum at $\widehat\gamma_\C=\rho^2$ dominates points with lower $\widehat\gamma_\C$.
\end{IEEEproof}
At either endpoint of~\eqref{eq:current-pareto-boundary}, one SNR is maximal and the other reaches $\rho^2$ times its maximum. Thus, $\rho$ determines the normalized boundary, while the individual maxima set its scale.

For $0<\mu<1$,~\modelref{eq:snr-constraints} gives $\tau\leq\min\{\gamma_\C/\mu,\gamma_\Sg/(1-\mu)\}$. Along~\eqref{eq:current-pareto-boundary}, one term increases as the other decreases. Their minimum is thus maximized at an endpoint or where they coincide, yielding
\begin{equation}
\tau^\star=
\begin{cases}
\bar\gamma_\C,&\bar\gamma_\C\leq\rho^2\bar\gamma_\Sg,\\
\bar\gamma_\Sg,&\rho^2\bar\gamma_\C\geq\bar\gamma_\Sg,\\
\displaystyle\frac{\bar\gamma_\C\bar\gamma_\Sg(1-\rho^2)}
{\bar\gamma_\C+\bar\gamma_\Sg-2\rho\sqrt{\bar\gamma_\C\bar\gamma_\Sg}},&\text{otherwise},
\end{cases}
\label{eq:optimal-current-value}
\end{equation}
where $\bar\gamma_\C=\gamma_\C^{\max}/\mu$ and $\bar\gamma_\Sg=\gamma_\Sg^{\max}/(1-\mu)$. The optimal $\widehat\gamma_\C^\star$ equals $1$, $\rho^2$, and $\tau^\star/\bar\gamma_\C$ in the three cases, respectively. In the third case, both SNR constraints hold with equality. To reduce numerical cancellation, we evaluate the denominator in this case as $(\sqrt{\bar\gamma_\C}-\sqrt{\bar\gamma_\Sg})^2+2(1-\rho)\sqrt{\bar\gamma_\C\bar\gamma_\Sg}$. For $\mu=0$ or $1$, we set $\widehat\gamma_\C^\star=\rho^2$ or $1$, respectively. If $\rho=1$, the matched current $J_\T^\star(\mathbf s_\T(u,v))=\sqrt{P_\T/A_\C}\,H_\C^*(\mathbf s_\T(u,v))$ achieves both individual maxima, with $\tau^\star=\min\{\bar\gamma_\C,\bar\gamma_\Sg\}$ for $0<\mu<1$.

\subsection{Aperture Shape Optimization}
\label{sec:aperture-shape}
Having derived the optimal currents for given aperture shapes, we now parameterize each shape by nodal displacements on a uniform rectangular grid.\footnote{In~\eqref{eq:problem}, we model $g_i-g_{i,0}$ as a continuous piecewise bilinear function on this fixed grid. By~\eqref{eq:box}, adjacent nodal displacements differ by at most $\xi_i$, yielding $|\partial_u(g_i-g_{i,0})|\leq\xi_i/\Delta u_i$ and $|\partial_v(g_i-g_{i,0})|\leq\xi_i/\Delta v_i$ within each cell. Thus, for Lipschitz $g_{i,0}$, the surface area is uniformly bounded.} Bilinear interpolation yields
\begin{equation}
g_i(u,v)=g_{i,0}(u,v)+\sum_{\ell=1}^{M_i}b_{i,\ell}(u,v)d_{i,\ell},
\label{eq:shape-representation}
\end{equation}
where $\mathbf d_i=[d_{i,1},\ldots,d_{i,M_i}]^{\mathsf T}\in\mathbb R^{M_i}$ collects the nodal displacements. For grid spacings $\Delta u_i$ and $\Delta v_i$, the weight of node $(u_{i,\ell},v_{i,\ell})$ is $b_{i,\ell}(u,v)=[1-|u-u_{i,\ell}|/\Delta u_i]_+[1-|v-v_{i,\ell}|/\Delta v_i]_+$, with $[x]_+=\max\{x,0\}$. Since the four weights in each cell are nonnegative and sum to one, enforcing $|d_{i,\ell}|\leq\xi_i/2$ at all nodes ensures~\modelref{eq:box} throughout the cell. We use Gauss--Legendre quadrature in each cell for channel integration and current normalization.

By~\eqref{eq:receive-reduced-snr} and~\modelref{eq:box}, we maximize $A_{\Sg,\R}$ once for all $\mu$. For each $\mu$, we then optimize the transmit shape with this gain fixed. The resulting subproblems are given by
\begin{equation}
\underset{|d_{i,\ell}|\leq\xi_i/2}{\max}\quad
F_i(\mathbf d_i)=
\begin{cases}
A_{\Sg,\R},&i=\R,\\
\tau^\star,&i=\T,
\end{cases}
\label{eq:shape-subproblems}
\end{equation}
where~\eqref{eq:optimal-current-value} gives $\tau^\star$ for $0<\mu<1$. At $\mu=0$, only the sensing SNR bounds $\tau$ in~\modelref{eq:snr-constraints}, so $F_\T=\gamma_\Sg^{\max}$. Similarly, $F_\T=\gamma_\C^{\max}$ at $\mu=1$.

Each nodal displacement affects both the channel responses and the surface Jacobian. Since $\partial g_i(u,v)/\partial d_{i,\ell}=b_{i,\ell}(u,v)$ by~\eqref{eq:shape-representation}, the product rule gives
\begin{equation}
\begin{aligned}
&\frac{\partial}{\partial d_{i,\ell}}
\int_{\mathcal U_i}\widetilde H_i(u,v)\zeta_i(u,v)\dd u\dd v\\
&=\int_{\mathcal U_i}\zeta_i(u,v)b_{i,\ell}(u,v)
\partial_{g_i}\widetilde H_i(u,v)\dd u\dd v\\
&\quad+\int_{\mathcal U_i}\frac{\widetilde H_i(u,v)}{\zeta_i(u,v)}
\sum_{a\in\{u,v\}}\partial_a g_i(u,v)\partial_a b_{i,\ell}(u,v)\dd u\dd v,
\end{aligned}
\label{eq:shape-integral-gradient}
\end{equation}
where $\widetilde H_i(u,v)$ represents the channel product in the integral and $\partial_{g_i}$ denotes differentiation with respect to $g_i(u,v)$. For the gains, this product reduces to the squared magnitude of the corresponding response. For example, to compute $\nabla_{\mathbf d_\T}A_\C$, we use $\partial_{g_\T}|H_\C(\mathbf s_\T(u,v))|^2=2\Re\{H_\C^*(\mathbf s_\T(u,v))\partial_{g_\T}H_\C(\mathbf s_\T(u,v))\}$.

For the numerator of~\eqref{eq:channel-correlation}, differentiating the product $\widetilde H_\T(u,v)=H_\C(\mathbf s_\T(u,v))H_{\Sg,\T}^*(\mathbf s_\T(u,v))$ gives
\begin{equation}
\begin{aligned}
&\partial_{g_\T}\widetilde H_\T(u,v)=
\partial_{g_\T}H_\C(\mathbf s_\T(u,v))\,H_{\Sg,\T}^*(\mathbf s_\T(u,v))\\
&\qquad{}+H_\C(\mathbf s_\T(u,v))
\left[\partial_{g_\T}H_{\Sg,\T}(\mathbf s_\T(u,v))\right]^*.
\end{aligned}
\label{eq:channel-product-derivative}
\end{equation}
The channel derivatives follow from the polarization projections of~\modelref{eq:green}. For $0<\rho<1$, differentiating both the magnitude of the numerator and the normalization factor in~\eqref{eq:channel-correlation} using~\eqref{eq:shape-integral-gradient} and~\eqref{eq:channel-product-derivative} yields
\begin{equation}
\begin{aligned}
\nabla_{\mathbf d_\T}\rho={}&
\frac{\Re\!\left\{e^{-\jj\varphi}\nabla_{\mathbf d_\T}
\int_{\mathcal U_\T}\widetilde H_\T(u,v)\zeta_\T(u,v)\dd u\dd v\right\}}
{\sqrt{A_\C A_{\Sg,\T}}}\\
&-\frac{\rho}{2}\left(\frac{\nabla_{\mathbf d_\T}A_\C}{A_\C}+
\frac{\nabla_{\mathbf d_\T}A_{\Sg,\T}}{A_{\Sg,\T}}\right).
\end{aligned}
\label{eq:shape-correlation-gradient}
\end{equation}
Equation~\eqref{eq:shape-integral-gradient} directly gives the gradient of $F_\R=A_{\Sg,\R}$. The transmit shape affects $F_\T$ through $A_\C$, $A_{\Sg,\T}$, and $\rho$. For $0<\mu<1$ and $0<\rho<1$, the chain rule applied to~\eqref{eq:optimal-current-value} yields
\begin{equation}
\nabla_{\mathbf d_\T}F_\T=
\frac{\partial\tau^\star}{\partial\bar\gamma_\C}\nabla_{\mathbf d_\T}\bar\gamma_\C+
\frac{\partial\tau^\star}{\partial\bar\gamma_\Sg}\nabla_{\mathbf d_\T}\bar\gamma_\Sg+
\frac{\partial\tau^\star}{\partial\rho}\nabla_{\mathbf d_\T}\rho,
\label{eq:shape-objective-gradient}
\end{equation}
which reduces to $\nabla_{\mathbf d_\T}\bar\gamma_\C$ and $\nabla_{\mathbf d_\T}\bar\gamma_\Sg$ in the first two cases of~\eqref{eq:optimal-current-value}, respectively. Only the third case requires $\nabla_{\mathbf d_\T}\rho$.

The projected gradient ascent update for~\eqref{eq:shape-subproblems} at iteration $k$ is given by
\begin{equation}
\mathbf d_i^{(k+1)}=
\Pi_i\!\left[\mathbf d_i^{(k)}+
\alpha_i^{(k)}\nabla_{\mathbf d_i}F_i(\mathbf d_i^{(k)})\right],
\label{eq:shape-update}
\end{equation}
where $[\Pi_i(\mathbf d_i)]_\ell=\min\{\xi_i/2,\max\{-\xi_i/2,d_{i,\ell}\}\}$ clips each displacement to its bounds. Armijo backtracking selects the step size $\alpha_i^{(k)}>0$ so that
\begin{equation}
F_i(\mathbf d_i^{(k+1)})-F_i(\mathbf d_i^{(k)})\geq
\omega\,\nabla_{\mathbf d_i}F_i(\mathbf d_i^{(k)})^{\mathsf T}\Delta\mathbf d_i^{(k)},
\label{eq:shape-armijo}
\end{equation}
where $\omega\in(0,1)$ controls the required increase and $\Delta\mathbf d_i^{(k)}=\mathbf d_i^{(k+1)}-\mathbf d_i^{(k)}$ denotes the projected step. After each rejected trial, we halve the step size, project again, and reevaluate $F_i$.

If backtracking fails or the objective gradient cannot be reliably evaluated, we resort to coordinate search. Specifically, we perturb one nodal displacement at a time by $\pm r_i$ and project each trial point onto the feasible set in~\eqref{eq:shape-subproblems}. If no point improves $F_i$, we halve the search radius $r_i$. Otherwise, we accept the best point. The search stops at the radius tolerance or iteration limit.

\begin{algorithm}[t]
\caption{Joint Source Current and Aperture Shape Design}
\label{alg:joint-design}
\begin{algorithmic}[1]
\Require Feasible $\mathbf d_\R,\mathbf d_\T$, grid, quadrature, and values of $\mu$.
\State Maximize $F_\R$ by projected gradient ascent with coordinate search as needed. Fix $\mathbf d_\R$.
\For{each $\mu$}
\Repeat
\State Evaluate $A_\C$, $A_{\Sg,\T}$, $\rho$, and $F_\T$.
\State Update $\mathbf d_\T$ via~\eqref{eq:shape-update}--\eqref{eq:shape-armijo} or coordinate search.
\Until{the radius tolerance or iteration limit is reached}
\State Obtain $J_\R^\star,J_\T^\star$ from~\eqref{eq:optimal-receive-current}, \eqref{eq:optimal-transmit-family}, and~\eqref{eq:optimal-current-value} with the endpoint cases. Compute $\gamma_\C,\gamma_\Sg$ via~\eqref{eq:snr}.
\EndFor
\end{algorithmic}
\end{algorithm}

\subsection{Computational Complexity}
\setlength{\abovedisplayskip}{4pt plus 2pt minus 1pt}
\setlength{\belowdisplayskip}{\abovedisplayskip}
\setlength{\belowdisplayshortskip}{\abovedisplayskip}
Algorithm~\ref{alg:joint-design} summarizes the proposed joint design. By~\eqref{eq:shape-armijo} and the coordinate search rule, each objective sequence is nondecreasing. With bounded surface areas and positive minimum propagation distances, each sequence is bounded above and thus converges. Each of the $Q_i$ quadrature points involves only four nodes, so evaluating $F_i$ or its gradient costs $O(Q_i+M_i)$. We solve one receive subproblem and $N_\mu$ transmit subproblems. Including current recovery and SNR evaluation for each $\mu$, the total complexity is \mbox{$O(\sum_i(I_i+B_i+2M_i C_i+N_\mu)(Q_i+M_i))$}, where $I_i$, $B_i$, and $C_i$ count iterations, backtracking trials, and coordinate searches (up to $2M_i$ candidates each), respectively.

\section{Numerical Results}
\label{sec:simulations}

In this section, we evaluate the C\&S performance of the proposed FCAPA scheme. Specifically, the centers of the two $L\times L$ reference regions are $1$~m apart along the $x$-axis. The user and target coordinates relative to the center of $\mathcal U_\T$ are $(20~\mathrm{m},20^\circ,10^\circ)$ and $(15~\mathrm{m},30^\circ,-20^\circ)$, respectively. Unless otherwise stated, we set $L=0.5$~m, $\lambda\approx0.03$~m, $\xi_\T=\xi_\R=\xi=0.12$~m, $P_\T=10^{-3}~\mathrm{A}^2$, $\hat{\mathbf u}_\C=\hat{\mathbf u}_\Sg=\hat{\mathbf u}_z$, $\sigma_\C^2=10$, $\sigma_\Sg^2=10^{-2}$, and $\beta_\Sg=10^{-8}$. We compare FCAPA with three benchmarks. i)~\textbf{CAPA}~\cite{capa_survey} optimizes the source currents on fixed apertures. ii)~\textbf{Conventional MIMO}~\cite{wang2024xlmimo} optimizes the beamforming weights of fixed planar arrays. iii)~\textbf{Flexible MIMO}~\cite{yang2025flexible} jointly optimizes the weights and aperture shapes using the same paraboloidal surface $g_{i,0}$ and deformation limits as FCAPA. Note that both MIMO schemes use a projected element spacing of $\lambda/2$ and an element area of $\lambda^2/(4\pi)$.

In Fig.~\ref{fig:snr-performance}\subref{fig:snr-tradeoff}, FCAPA's boundary extends furthest toward the upper right, yielding the best C\&S tradeoff. The stars in Fig.~\ref{fig:snr-performance}\subref{fig:snr-weight} mark $\mu^\star=\gamma_\C^{\max}/(\gamma_\C^{\max}+\gamma_\Sg^{\max})\approx0.65540$, at which the two normalized SNRs of CAPA are equal. At $\mu^\star$, FCAPA gains $2.66$~dB over CAPA in both SNRs. The gains coincide since both SNR constraints in~\eqref{eq:snr-constraints} are active for FCAPA and CAPA, fixing $\gamma_\C/\gamma_\Sg=\mu^\star/(1-\mu^\star)$.

To isolate each aperture's contribution, Table~\ref{tab:txrx-shapes} compares four configurations with reoptimized currents. With both shapes fixed, FCAPA gains $0.52$~dB over CAPA. Relative to this configuration, TX-only, RX-only, and joint optimization improve both SNRs by $1.50$, $0.64$, and $2.14$~dB, respectively. Under RX-only optimization, a higher $A_{\Sg,\R}$ in~\eqref{eq:receive-reduced-snr} reduces the illumination needed for a given sensing SNR, allowing the transmitter to direct more power toward the user.

\setcounter{figure}{1}
\captionsetup[subfloat]{farskip=0pt,captionskip=2pt}
\setlength{\floatsep}{6pt plus 2pt minus 2pt}
\setlength{\textfloatsep}{7pt plus 2pt minus 2pt}
\setlength{\dbltextfloatsep}{7pt plus 2pt minus 2pt}
\setlength{\abovecaptionskip}{4pt}
\begin{figure}[t]
\centering
\subfloat[SNR tradeoff]{\includegraphics[width=0.49\columnwidth]{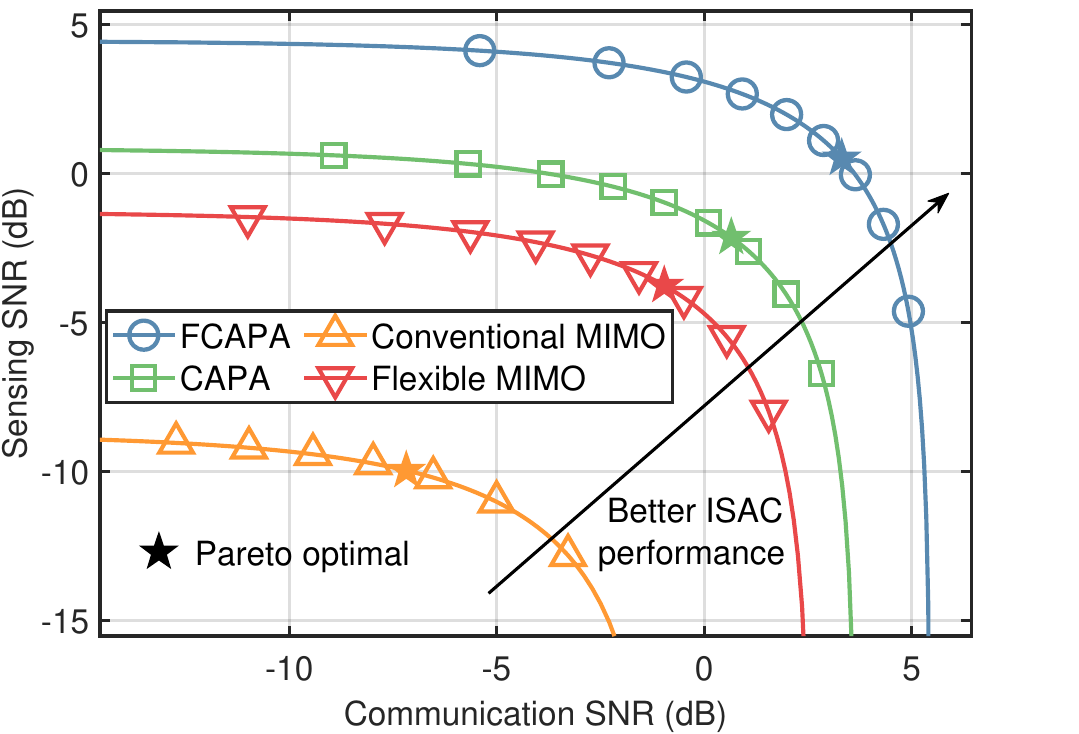}\label{fig:snr-tradeoff}}\hfil
\subfloat[SNRs versus $\mu$]{\includegraphics[width=0.49\columnwidth]{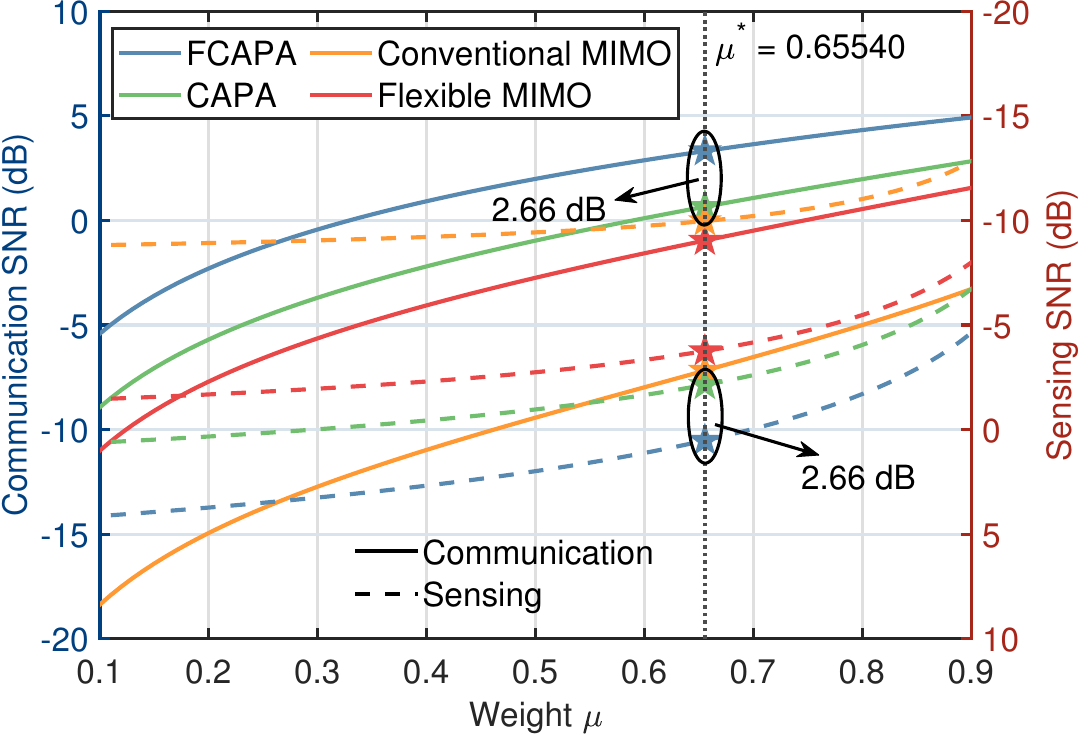}\label{fig:snr-weight}}
\caption{C\&S performance of different schemes.}
\label{fig:snr-performance}
\end{figure}

\begin{table*}[t]
\centering
\caption{C\&S SNRs for different shape configurations at $\mu^\star=0.65540$.}
\label{tab:txrx-shapes}
\small
\setlength{\tabcolsep}{4.6pt}
\begin{tabular}{@{}l*{8}{c}@{}}
\toprule
\multicolumn{1}{c}{\multirow{2}{*}[-0.4ex]{\textbf{Scheme}}} & \multicolumn{2}{c}{fixed/fixed} & \multicolumn{2}{c}{TX-only} & \multicolumn{2}{c}{RX-only} & \multicolumn{2}{c}{joint}\\
\cmidrule(lr){2-3}\cmidrule(lr){4-5}\cmidrule(lr){6-7}\cmidrule(lr){8-9}
 & $\gamma_\C$ (dB) & $\gamma_\Sg$ (dB) & $\gamma_\C$ (dB) & $\gamma_\Sg$ (dB) & $\gamma_\C$ (dB) & $\gamma_\Sg$ (dB) & $\gamma_\C$ (dB) & $\gamma_\Sg$ (dB)\\
\midrule
Conventional MIMO & $-7.180$ & $-9.972$ & $-7.180$ & $-9.972$ & $-7.180$ & $-9.972$ & $-7.180$ & $-9.972$\\
Flexible MIMO & $-5.943$ & $-8.735$ & $-2.927$ & $-5.719$ & $-3.983$ & $-6.775$ & $-0.963$ & $-3.755$\\
CAPA & $0.653$ & $-2.139$ & $0.653$ & $-2.139$ & $0.653$ & $-2.139$ & $0.653$ & $-2.139$\\
\textbf{FCAPA (Proposed)} & $\mathbf{1.175}$ & $\mathbf{-1.617}$ & $\mathbf{2.671}$ & $\mathbf{-0.121}$ & $\mathbf{1.820}$ & $\mathbf{-0.972}$ & $\mathbf{3.315}$ & $\mathbf{0.522}$\\
\bottomrule
\end{tabular}
\end{table*}

\begin{figure}[!t]
\centering
\subfloat[FCAPA]{\includegraphics[width=0.49\columnwidth]{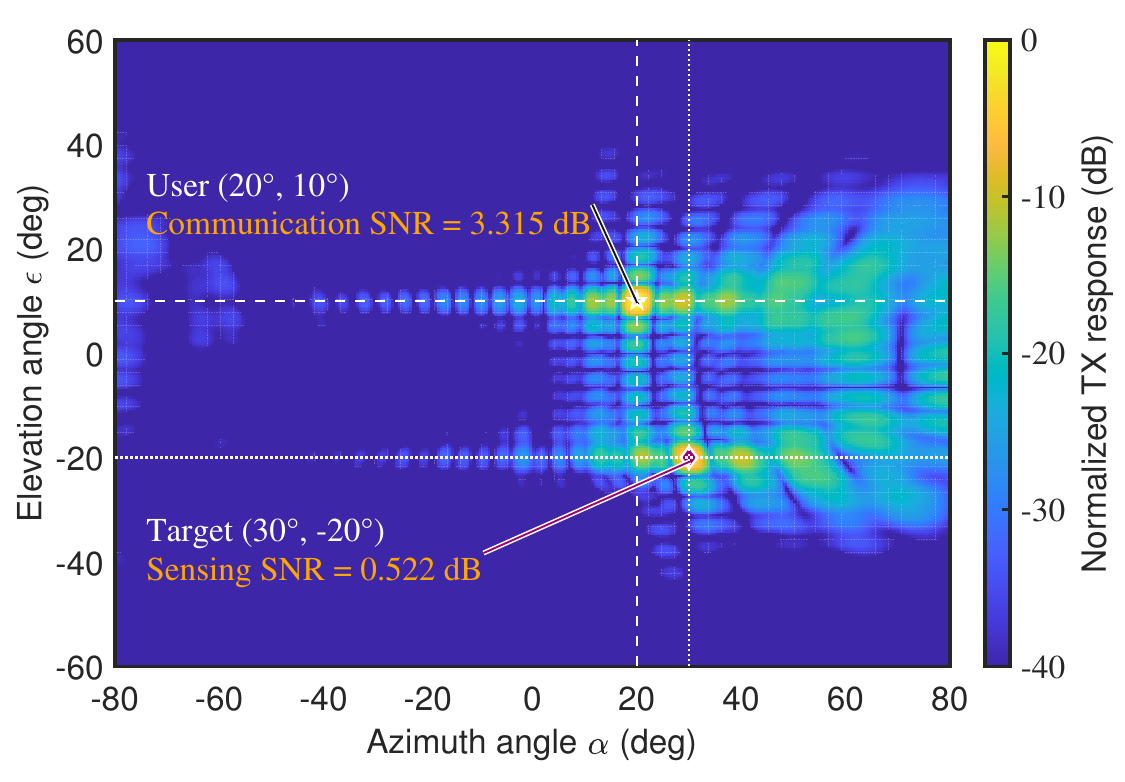}\label{fig:beam-fcapa}}\hfil
\subfloat[CAPA]{\includegraphics[width=0.49\columnwidth]{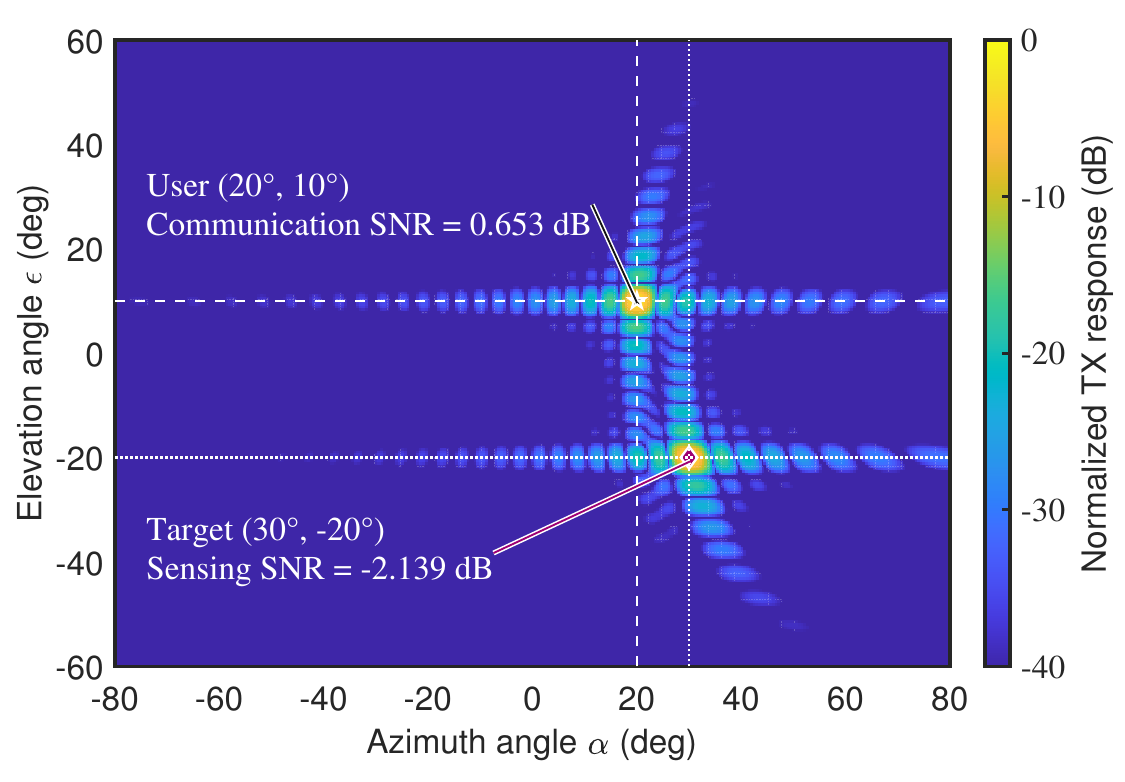}\label{fig:beam-capa}}
\caption{Transmit beampatterns normalized to the FCAPA peak.}
\label{fig:beampatterns}
\end{figure}

Fig.~\ref{fig:beampatterns} compares the transmit beampatterns of FCAPA and CAPA at $\mu^\star$. Despite higher sidelobes in some directions, FCAPA delivers more power to the user. As indicated by~\eqref{eq:receive-reduced-snr}, the sensing SNR improves through both stronger target illumination and higher receive gain.

\begin{figure}[!t]
\centering
\subfloat[Communication SNR]{\includegraphics[width=0.49\columnwidth]{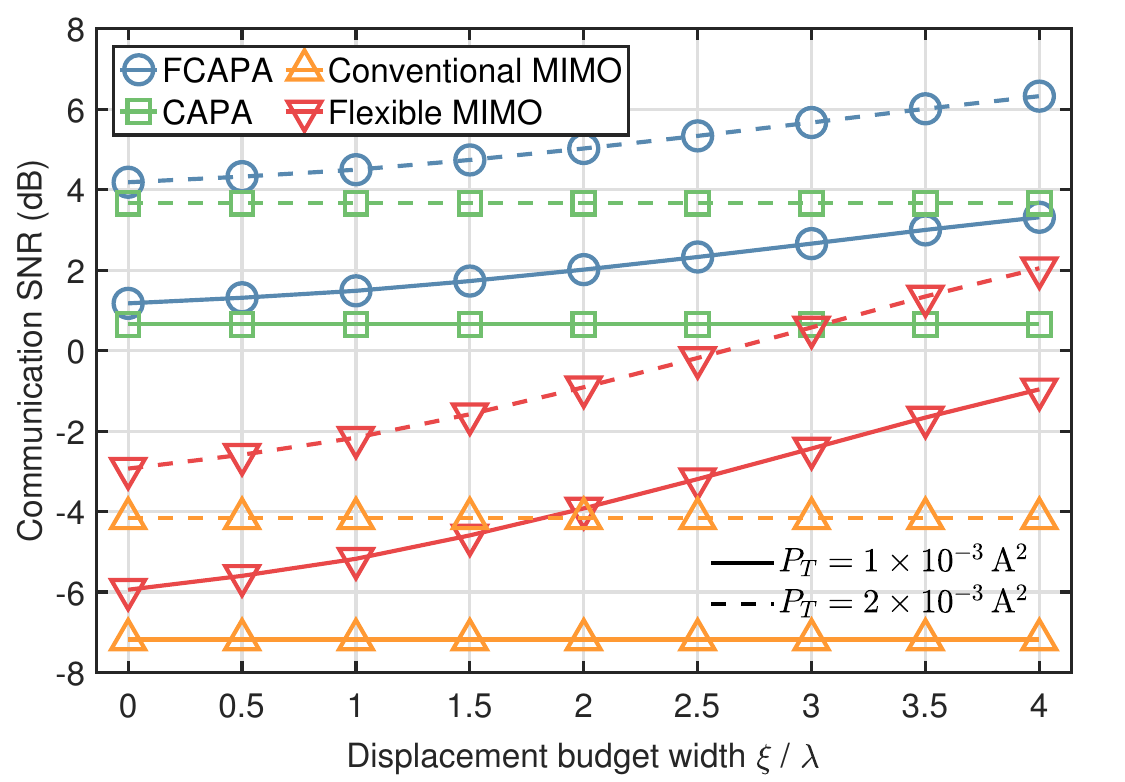}\label{fig:deformation-comm}}\hfil
\subfloat[Sensing SNR]{\includegraphics[width=0.49\columnwidth]{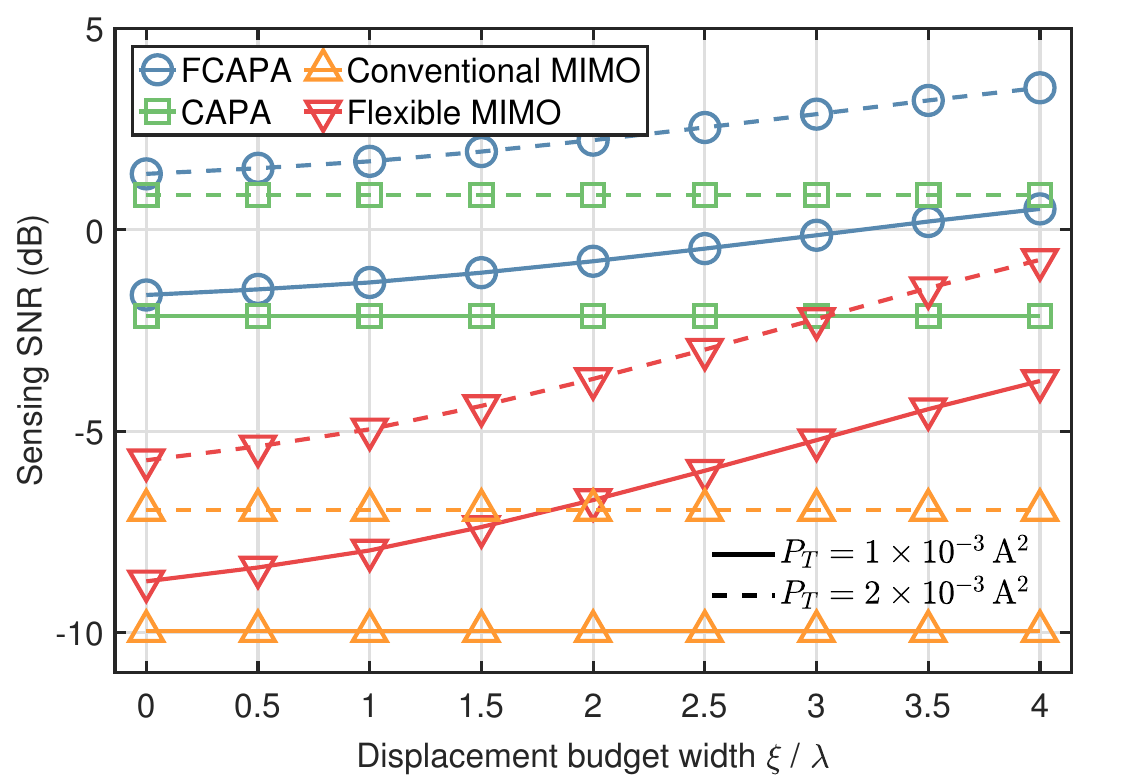}\label{fig:deformation-sens}}
\caption{SNRs versus $\xi/\lambda$ for two transmit power budgets at $\mu^\star$.}
\label{fig:deformation}
\end{figure}

Fig.~\ref{fig:deformation} compares both SNRs versus $\xi$ at two power levels. Larger deformations increase the surface areas and channel gains in this setup. FCAPA's lead over CAPA grows from $0.52$ to $2.66$~dB, while flexible MIMO also benefits from shaping and narrows the gap. Furthermore, both SNRs scale linearly with $P_\T$, so doubling it adds $3.01$~dB for all schemes and preserves FCAPA's lead.

\begin{figure}[!t]
\centering
\includegraphics[width=0.7\columnwidth]{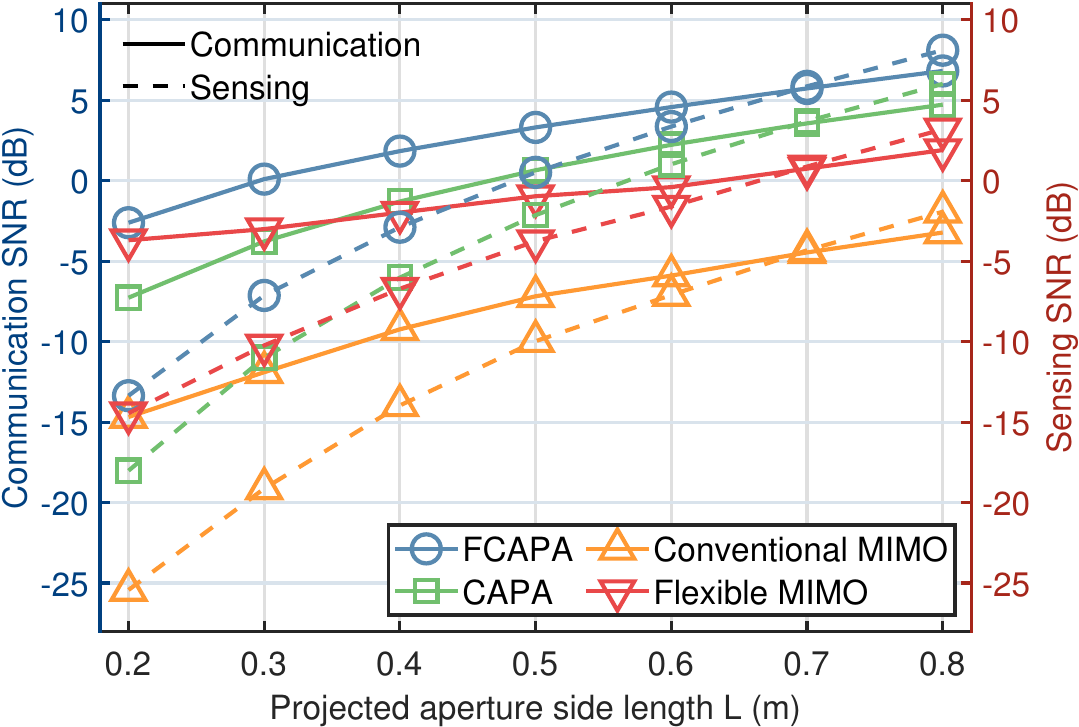}
\caption{SNRs versus $L$ at $\xi=0.12$~m and $P_\T=10^{-3}~\mathrm{A}^2$.}
\label{fig:aperture-size}
\end{figure}

Fig.~\ref{fig:aperture-size} compares the four schemes for different values of $L$. FCAPA consistently achieves the highest C\&S SNRs. However, at fixed $\xi$, the gains over CAPA decrease as $L$ increases. This trend can be explained by the fact that, for a fixed number of nodes, a larger aperture leads to a greater spacing between adjacent nodes. Consequently, the same displacement difference produces a smaller change in surface slope, resulting in a smaller relative increase in surface area.

\section{Conclusion}
\label{sec:conclusion}
This paper introduced FCAPA for downlink ISAC. For given aperture shapes, the optimal source currents and the SNR Pareto boundary were derived in closed form. Under optimal combining, the receive gain scales the sensing SNR uniformly along this boundary. Thus, the receive aperture shape need only be optimized once. Simulations showed that by reoptimizing the transmit current, FCAPA can translate the gain from reshaping only the receive aperture into improvements in both SNRs.

\bibliographystyle{IEEEtran}
\bibliography{references}

\begin{thebibliography}{10}
\providecommand{\url}[1]{#1}
\csname url@samestyle\endcsname
\providecommand{\newblock}{\relax}
\providecommand{\bibinfo}[2]{#2}
\providecommand{\BIBentrySTDinterwordspacing}{\spaceskip=0pt\relax}
\providecommand{\BIBentryALTinterwordstretchfactor}{4}
\providecommand{\BIBentryALTinterwordspacing}{\spaceskip=\fontdimen2\font plus
\BIBentryALTinterwordstretchfactor\fontdimen3\font minus
  \fontdimen4\font\relax}
\providecommand{\BIBforeignlanguage}[2]{{%
\expandafter\ifx\csname l@#1\endcsname\relax
\typeout{** WARNING: IEEEtran.bst: No hyphenation pattern has been}%
\typeout{** loaded for the language `#1'. Using the pattern for}%
\typeout{** the default language instead.}%
\else
\language=\csname l@#1\endcsname
\fi
#2}}
\providecommand{\BIBdecl}{\relax}
\BIBdecl

\bibitem{liu2022isac}
F.~Liu \emph{et~al.}, ``Integrated sensing and communications: Toward
  dual-functional wireless networks for {6G} and beyond,'' \emph{IEEE J. Sel.
  Areas Commun.}, vol.~40, no.~6, pp. 1728--1767, Jun. 2022.

\bibitem{mao2026ma_isac}
T.~Mao \emph{et~al.}, ``Movable-antenna-empowered {ISAC}: {3D} ambiguity
  function analysis, waveform design and antenna position optimization,''
  \emph{arXiv preprint arXiv:2609.34737}, 2026.

\bibitem{wang2024xlmimo}
Z.~Wang \emph{et~al.}, ``A tutorial on extremely large-scale {MIMO} for {6G}:
  Fundamentals, signal processing, and applications,'' \emph{IEEE Commun.
  Surveys Tuts.}, vol.~26, no.~3, pp. 1560--1605, 3rd Quart. 2024.

\bibitem{yang2025flexible}
S.~Yang \emph{et~al.}, ``Flexible antenna arrays for wireless communications:
  Modeling and performance evaluation,'' \emph{IEEE Trans. Wireless Commun.},
  vol.~24, no.~6, pp. 4937--4951, Jun. 2025.

\bibitem{capa_survey}
Y.~Liu, C.~Ouyang, Z.~Wang, J.~Xu, X.~Mu, and Z.~Ding, ``{CAPA}:
  Continuous-aperture arrays for revolutionizing {6G} wireless
  communications,'' \emph{IEEE Wireless Commun.}, vol.~32, no.~4, pp. 38--45,
  Aug. 2025.

\bibitem{capa_isac}
Y.~Zhang, C.~Ouyang, H.~Shan, Y.~Liu, Y.~Zhou, and Z.~Shi, ``Exploiting
  continuous-aperture arrays in integrated sensing and communication systems,''
  \emph{IEEE Trans. Wireless Commun.}, vol.~24, no.~11, pp. 9539--9555, Nov.
  2025.

\bibitem{rate_crb}
Y.~Zhang \emph{et~al.}, ``Continuous-aperture array for integrated sensing and
  communication: Rate-{CRB} tradeoff,'' \emph{IEEE Trans. Wireless Commun.},
  vol.~25, pp. 4215--4230, 2026.

\bibitem{uplink_capa}
B.~Zhao, C.~Ouyang, X.~Zhang, H.~Shin, and Y.~Liu, ``Downlink and uplink {ISAC}
  in continuous-aperture array ({CAPA}) systems,'' \emph{IEEE Trans. Wireless
  Commun.}, vol.~25, pp. 3592--3609, 2026.

\bibitem{fim_isac}
Q.~Zhang \emph{et~al.}, ``{Cram{\'e}r--Rao} bound minimization for flexible
  intelligent metasurface-enabled {ISAC} systems,'' \emph{IEEE Trans. Veh.
  Technol.}, vol.~75, no.~10, pp. 25\,331--25\,336, Oct. 2026.

\bibitem{fcapa_final}
K.~R.~R. Ranasinghe, Z.~Wang, G.~T.~F. {de Abreu}, and E.~Bj{\"o}rnson,
  ``Flexible continuous aperture arrays,'' \emph{IEEE J. Sel. Areas Commun.},
  vol.~44, pp. 6809--6824, 2026.

\end{thebibliography}
\end{document}